\documentclass[conference]{IEEEtran}
\IEEEoverridecommandlockouts
\usepackage{cite}
\usepackage{amsmath,amssymb,amsfonts}
\usepackage{algorithmic}
\usepackage{graphicx}
\usepackage{textcomp}
\usepackage{xcolor}
\def\BibTeX{{\rm B\kern-.05em{\sc i\kern-.025em b}\kern-.08em
    T\kern-.1667em\lower.7ex\hbox{E}\kern-.125emX}}

\usepackage{amsmath, amsthm}
    
\usepackage{graphicx, xcolor} % xcolor instead of color
\usepackage{tikz}
\usetikzlibrary{arrows.meta,calc,positioning}
\definecolor{figStroke}{RGB}{57,73,86}
\definecolor{figMuted}{RGB}{111,126,137}
\definecolor{figNeutral}{RGB}{247,249,250}
\definecolor{figQuant}{RGB}{250,245,236}
\definecolor{figGeom}{RGB}{231,244,236}
\definecolor{figCodec}{RGB}{232,241,251}
\definecolor{figBudget}{RGB}{242,236,250}
\definecolor{figGeomDark}{RGB}{49,106,73}
\definecolor{figCodecDark}{RGB}{47,91,145}
\definecolor{figBudgetDark}{RGB}{107,72,135}
\definecolor{figAccent}{RGB}{107,72,135}
\definecolor{figWarn}{RGB}{165,76,51}
\usepackage{hyperref, url}
\usepackage{siunitx}
\usepackage{threeparttable}
\usepackage{array}
\usepackage{amsthm}

\usepackage{booktabs, multirow}
\usepackage{caption}
\usepackage{subcaption}
\usepackage{enumitem}
\usepackage{setspace}

\usepackage[most]{tcolorbox}
\tcbuselibrary{theorems}
\usepackage[most]{tcolorbox}
\usepackage{amsmath,amsthm}
\usepackage{xparse} % for custom command parsing

\usepackage[most]{tcolorbox}
\definecolor{xnygDarkGreen}{RGB}{48,88,67}
\definecolor{xnygLightGreen}{RGB}{246,249,246}

\newtcolorbox{takeawaybox}{
  enhanced,
  colback=xnygLightGreen,
  colframe=xnygDarkGreen,
  boxrule=0.65pt,
  arc=1.5mm,
  boxsep=0pt,
  left=1.8mm,
  right=1.8mm,
  top=1.3mm,
  bottom=1.3mm,
  before skip=5pt,
  after skip=6pt,
}

\newcommand{\projectName}{XnYGZip}

\usepackage[ruled, linesnumbered, norelsize]{algorithm2e}
\usepackage{colortbl}
\definecolor{dg}{HTML}{C8E6C9}  % dark green  – excellent
\definecolor{lg}{HTML}{E8F5E9}  % light green – good
\definecolor{ly}{HTML}{FFF9C4}  % light yellow – marginal
\definecolor{lr}{HTML}{FFCDD2}  % light red   – poor
\definecolor{dr}{HTML}{EF9A9A}  % dark red    – failure

\begin{document}

\title{\projectName{}: GPU-Native Spatial Coding for Error-Bounded Point Cloud Compression
% \ifCLASSOPTIONpeerreview
% \else
% \thanks{Omitted for Blind Review}
% \fi
}
\author{
\IEEEauthorblockN{
Youyuan Liu\textsuperscript{*},
Ruoyu Li\textsuperscript{\#},
Longtao Zhang\textsuperscript{\#},
Bo Jiang\textsuperscript{*},
Taolue Yang\textsuperscript{*},
Qi Chen\textsuperscript{*}, \\
Kai Zhao\textsuperscript{\#},
Sheng Di\textsuperscript{$\dagger$},
Eduard Dragut\textsuperscript{*},
Sian Jin\textsuperscript{*}
}
\IEEEauthorblockA{
\textsuperscript{*}Temple University, Philadelphia, PA, USA \\
\textsuperscript{\#}Florida State University, Tallahassee, FL, USA \\
\textsuperscript{$\dagger$}Argonne National Laboratory, Lemont, IL, USA \\
\{youyuan.liu, bo.jiang, taolue.yang, qi.chen0004, edragut, sian.jin\}@temple.edu \\
\{rl13m, lzhang11, kai.zhao\}@fsu.edu;
sdi1@anl.gov
}
}

\newcommand{\authorsclear}{Youyuan Liu, Ruoyu Li, Longtao Zhang, Bo Jiang, Taolue Yang, Qi Chen, Kai Zhao, Sheng Di, Eduard Dragut, Sian Jin}

% \author{
%     \IEEEauthorblockN{Youyuan Liu\IEEEauthorrefmark{1}\IEEEauthorrefmark{2}, Robert Underwood\IEEEauthorrefmark{1}, Maxwell Fleming\IEEEauthorrefmark{3}, Dana Golden\IEEEauthorrefmark{3}, Jeffrey Wang\IEEEauthorrefmark{3}}
%     \IEEEauthorblockN{Barron YoungSmith\IEEEauthorrefmark{3}, Tisi Barlock\IEEEauthorrefmark{3},  Sandeep Madireddy\IEEEauthorrefmark{1}, Sian Jin\IEEEauthorrefmark{2}}
%     \IEEEauthorblockA{\IEEEauthorrefmark{1}Argonne National Laboratory, Mathematics and Computer Science Division
%     \\\{youyuan.liu, runderwood, smadireddy\}@anl.gov}
%     \IEEEauthorblockA{\IEEEauthorrefmark{2}Temple University, Department of Computer and Information Sciences
%     \\\{youyuan.liu, sian.jin\}@temple.edu}
%     \IEEEauthorblockA{\IEEEauthorrefmark{3}Argonne National Laboratory, Decision and Infrastructure Sciences Division
%     \\\{flemingm,dgolden,byoungsmith,tbarlock\}@anl.gov}
%     \IEEEauthorblockA{\IEEEauthorrefmark{4}Argonne National Laboratory, Transportation and Power Systems
%     \\jeffrey.wang@anl.gov}
% }

% \ifCLASSOPTIONpeerreview
% \IEEEpeerreviewmaketitle 
% \else
\maketitle
% \fi

\begin{abstract}
GPU-accelerated scientific simulations produce massive particle
datasets in device memory, making data movement and storage
major output bottlenecks. CPU compression requires transferring
raw coordinates to the host, while GPU-native compression often
uses small, independent chunks that fragment spatial redundancy.
We present \projectName{}, a GPU-native, error-bounded compressor
that co-designs spatial representations with GPU execution
granularity. Hierarchical truncated-octahedral grouping shares
coarse spatial keys while preserving quantized positions through
exact $3k$-bit coset residuals at level $k$. Compact local coding
reduces key and count overhead, while sampling-guided candidate
selection limits encoding work. Each chunk selects its smallest
evaluated representation using complete bit costs, and device-side
assembly produces the output stream. Across six scientific point
clouds and seven strict Euclidean error bounds, \projectName{}
achieves a 2.12$\times$ geometric-mean compression-ratio improvement
and up to 10.8$\times$ over the strongest valid GPU baseline
at each operating point. It requires more encoding work than
the fastest GPU codecs but retains competitive decompression:
on an RTX PRO 6000, its per-bound geometric-mean decoding
throughput is 1.18--1.32$\times$ that of the fastest valid
competing decoder selected separately for each operating point.
In GPU-accelerated LAMMPS, the smaller streams reduce
snapshot-output latency by up to 2.85$\times$ and output-induced
simulation overhead by up to 65\%, while preserving the examined
structural statistics. These results demonstrate how adaptive
physical encoding can reduce scientific data management costs
despite additional GPU compression work.
\end{abstract}


\section{Introduction}
\label{sec:intro}

Compression is a fundamental technique in database and data management
systems, where it reduces storage footprints, accelerates query
processing, and mitigates I/O
bottlenecks~\cite{kuschewski2023btrblocks,shanbhag2022gpuinteger,afroozeh2024gpu}.
These benefits depend on both the compactness of the physical
representation and the cost of producing and accessing it.
For GPU-resident data, the encoding must support massively
parallel execution~\cite{shanbhag2022gpuinteger,afroozeh2024gpu}.
Scientific particle data adds a geometric fidelity constraint,
requiring representations that balance storage efficiency,
data movement, and encoding and decoding costs under a
reconstruction-error bound~\cite{LCP,vldb2026liu}.

These requirements arise in simulations that generate millions or
billions of particle coordinates directly in GPU
memory~\cite{HACC,EXAALT2021}.
Although acceleration shortens computation time, snapshots must
still be exported for storage, visualization, and analysis~\cite{GODOY2020100561}.
In cosmology simulations, a single particle file can contain
approximately 1.07 billion particles, while a complete snapshot
spans hundreds of files and exceeds a
terabyte~\cite{vldb2026liu,HACC}.
Repeated snapshots compound transfer and storage costs.
Lossless compression often provides limited reduction for
high-precision coordinates, motivating error-bounded lossy
compression~\cite{vldb2026liu,LCP}.
A Euclidean error bound limits each reconstructed particle's
displacement.

Compressing coordinates before they leave device memory reduces
the outgoing data volume. A CPU compressor requires
transferring uncompressed coordinates to the host, whereas
GPU compression can transfer the encoded stream.
However, producing compact streams requires more than parallelizing
a CPU implementation. XnYZip combines body-centered cubic (BCC)
quantization with global spatial aggregation and entropy
coding~\cite{vldb2026liu}; GPU-native GPZ processes independent
particle chunks to expose parallelism~\cite{li2026gpz}.
This local execution limits the spatial redundancy available
to each encoder.

\emph{Efficient quantization geometry alone does not guarantee
a compact GPU bitstream.}
When points assigned to the same quantized cell occur in different
chunks, each chunk must describe that cell separately.
Fig.~\ref{fig:chunk-motivation} illustrates this duplication:
one chunk boundary increases four global run-length descriptors
to five local descriptors.
Each chunk must amortize spatial keys, counts, and metadata
over relatively few points.
Recovering compactness through coarser grouping introduces another
trade-off: fewer keys must offset additional residual bits,
so the preferred representation depends on local occupancy.
Evaluating alternatives can require repeated sorting
and run analysis.
The challenge is therefore to recover compact spatial coding
within independent GPU work units while controlling the cost
of representation selection and reconstruction.

We introduce \projectName{}, a GPU-native, error-bounded point-cloud
compressor that combines compact chunk-local spatial coding with
cost-aware representation selection.
Building on XnYZip's BCC quantizer, we redesign the subsequent
encoding for independent GPU execution.
BCC quantization remains the only lossy step; hierarchical
representation and integer coding preserve the quantized
coordinates exactly.
The design combines three complementary mechanisms.

First, \emph{hierarchical spatial grouping} represents neighboring
fine-lattice positions through shared coarse truncated-octahedral
(TO) keys.
At hierarchy level $k$, an exact $3k$-bit coset index identifies
each point's fine-lattice position within its coarse cell.
Grouping is beneficial when savings in spatial keys and counts
outweigh residual and metadata costs.
In exhaustive-search ablations, hierarchical grouping reduces
compressed size by up to 29.1\% relative to flat BCC coding
with grouped bit widths.

Second, \emph{bit-efficient local coding} combines compact spatial
keys, run-length and delta coding, and group-wise integer widths
without global entropy coding.
Across the evaluated dataset--bound combinations, grouped widths
reduce compressed size by a median of 15.6\% and up to 45.6\%
relative to a single width per chunk.

Third, \emph{budgeted representation selection} controls the cost
of evaluating alternative encodings.
A sampling pass identifies promising lattice modes, and each chunk
selects among the shortlisted modes and direct-storage alternatives
using complete encoded bit costs.
Device-side scan and gather assemble the variable-length payloads
into a contiguous stream.
The default shortlist stays within 0.33\% of exhaustive-search
compressed size across the tested operating points while improving
encoding throughput by 1.11--1.96$\times$ in per-dataset aggregates.

The design favors compact outputs with efficient parallel decoding:
additional encoding work can be worthwhile when a smaller stream
reduces transfer and writing time.
We evaluate this trade-off across six scientific point clouds,
seven strict Euclidean error bounds, and two GPU architectures.
\projectName{} achieves a geometric-mean compression-ratio
improvement of 2.12$\times$ and a maximum improvement of 10.8$\times$
over the strongest valid GPU baseline at each operating point.
Compared with the same BCC quantization followed by GPU-FOR integer
encoding, its geometric-mean advantage is 3.76$\times$,
demonstrating the benefit of spatial coding beyond the quantizer.
On an RTX PRO 6000, default compression throughput is
0.53--0.72$\times$ GPZ's in per-bound geometric means,
while decompression throughput is 1.18--1.32$\times$ the fastest
valid competing decoder under the same aggregation;
A100 measurements show a larger encoding trade-off.
In GPU-accelerated LAMMPS~\cite{thompson2022lammps},
snapshot output is 2.70--2.85$\times$ faster than raw output
and 1.16--1.23$\times$ faster than GPZ, reducing output-induced
simulation overhead by up to 65\%.
Reconstructed radial-distribution and coordination statistics
assess preservation of particle structure.

Our main contributions are:
\begin{itemize}
    \item We develop a chunk-local spatial representation combining
    hierarchical TO grouping, exact $3k$-bit coset residuals,
    and compact key and count encodings.
    A break-even condition identifies when grouping reduces
    encoded size without additional distortion.

    \item We develop a block-parallel compressor and decompressor
    with sampling-guided candidate selection, exact per-chunk
    bit-cost comparisons, and device-side assembly of
    variable-length payloads.

    \item Controlled ablations and a BCC + GPU-FOR reference
    distinguish the contributions of local coding, hierarchical
    grouping, residual representation, and candidate selection.

    \item Integration with GPU-accelerated LAMMPS demonstrates
    reduced snapshot latency and simulation overhead, with
    device-to-host and write volume approximately 2.9$\times$
    smaller than raw output.
    Downstream structural statistics assess reconstructed
    snapshot fidelity.
\end{itemize}
\section{Background and Related Work}
\label{sec:background}

\subsection{Physical Encoding in Database Systems}

Database compression balances storage reduction with the cost of
accessing and processing encoded values~\cite{Abadi2006sigmod}.
LeCo~\cite{liu2024leco} exploits serial correlations to reduce
prediction residuals, BUFF~\cite{buff} decomposes bounded-precision
floating-point values to support compression and queries, and
ALP~\cite{alp} uses adaptive, vector-friendly floating-point
representations. Lossless time-series compressors such as Gorilla, Chimp,
and Elf exploit temporal and bit-level redundancy in
floating-point values~\cite{gorilla,Chimp,Elf}.
These systems demonstrate how representations tailored to data
characteristics can improve storage efficiency and downstream access.
Our setting introduces a spatial requirement: the representation must
encode 3D particle positions under an explicit
Euclidean error bound.

Adaptive formats further recognize that no single encoding performs
best across all data blocks~\cite{Machete}.
BtrBlocks~\cite{kuschewski2023btrblocks} selects lightweight column
encodings to balance compressed size and decoding speed, while
Vortex~\cite{vortex} supports composable encodings for columnar data.
Forward Encodings~\cite{prammer2023forward} examines how integer
representations affect scans on skewed data.
We share the principle of adapting physical encodings to local data
characteristics.
Our candidate representations, however, capture spatial occupancy
through fine or coarse lattice keys, multiplicities, and exact
residuals. Their selection must account for both complete encoded
size and the GPU cost of evaluating alternatives.

GPU database compression makes execution granularity an additional
design consideration.
GPU-FOR, GPU-DFOR, and GPU-RFOR~\cite{shanbhag2022gpuinteger}
organize integer decoding around parallel tiles.
FastLanes~\cite{afroozeh2023fastlanes} designs compression layouts
for parallel decoding, and its GPU
extension~\cite{afroozeh2024gpu} examines GPU execution and
register-pressure trade-offs. BitWeaving further illustrates how bit-level data layouts can accelerate database scans~\cite{bitweaving}.
These works motivate designing representation and execution together.
They provide general integer and columnar coding mechanisms while
our focus is recovering spatial redundancy within independently
encoded particle chunks.
Section~\ref{sec:eval-ablation} compares our representation with
the same BCC quantization followed by the GPU-FOR family,
measuring the additional benefit of spatial coding.

\subsection{Error-Bounded Scientific Compression}

Scientific lossy compression reduces data volume subject to a
reconstruction-error constraint~\cite{di2016fast,di2025survey,qpet,Jiao2022}.
SZ~\cite{sz3}, ZFP~\cite{zfp}, and
MGARD~\cite{ainsworth2018multilevel} provide error-controlled
compression for numerical data.
For particle coordinates, we require a geometric guarantee:
for a point $\mathbf p\in\mathbb R^3$ and its reconstruction
$\hat{\mathbf p}$,
\begin{equation}
    \|\mathbf p-\hat{\mathbf p}\|_2\leq\varepsilon.
    \label{eq:bg-l2}
\end{equation}
A coordinate-wise bound of $\varepsilon$ would instead permit
Euclidean displacement up to $\sqrt{3}\,\varepsilon$.
We therefore distinguish the quantization that controls geometric
error from the subsequent lossless encoding that determines
stored size.

GPU scientific compressors address the cost of producing compact
representations in device memory.
cuSZ~\cite{tian2020cusz}, FZ-GPU~\cite{zhang2023fzgpu},
and cuSZp/cuSZp2~\cite{huang2023cuszp,huang2024cuszp2}
combine GPU-oriented prediction, quantization, and lightweight coding.
cuSZ-i~\cite{liu2024cuszi} and FSZ~\cite{huang2026fsz}
further improve compression through prediction.
These methods primarily target ordered numerical arrays.
Particle data instead offers geometric relationships that need
not follow array order, motivating spatial organization before
integer encoding.

\subsection{Spatial Coding and GPU Particle Compression}

Point-cloud codecs exploit spatial structure through different
representations.
MPEG V-PCC~\cite{VPCC} uses projection-based coding, while
G-PCC includes octree-based representations~\cite{cao2019survey}.
For scientific particles, LCP~\cite{LCP} combines spatial reordering
and partitioning with error-bounded compression.
XnYZip~\cite{vldb2026liu} develops BCC lattice quantization,
whose Voronoi cells are truncated octahedra, together with global
spatial aggregation and entropy coding.

Our work builds on XnYZip's BCC quantization and addresses the
coding challenges introduced by chunk-parallel GPU execution.
Restricting aggregation to independent chunks fragments spatial
redundancy and duplicates cell descriptors. Recovering compactness
through coarse grouping introduces a second trade-off: fewer keys
must offset residual bits for every point, making the preferred
representation depend on local occupancy. Evaluating these alternatives
can require repeated sorting and run analysis.
We address these challenges through hierarchical TO keys
with exact $3k$-bit coset residuals, compact local encodings, and
budgeted selection using complete per-chunk bit costs.
The resulting streams preserve quantized positions exactly and
support independent parallel decoding.

GPZ~\cite{li2026gpz} is the closest GPU-native particle compressor.
It already combines block-local spatial segmentation, sorting,
run-length encoding, and stream compaction.
Our contribution therefore does not lie in introducing these
GPU processing stages.
It lies in the spatial representations evaluated within each chunk
and the strategy used to select them.
Hierarchical grouping trades fewer occupied spatial keys against
an exact residual budget, while local integer coding reduces
descriptor overhead.
Sampling limits repeated candidate evaluation, and exact bit-cost
comparison selects among the retained representations.
The resulting design targets smaller independently decodable
streams while controlling GPU encoding work.
\section{Design Principles}
\label{sec:design}

\projectName{} builds on XnYZip's BCC quantization while organizing
the subsequent spatial encoding around independent GPU work units.
XnYZip combines spatial reorganization, run-length encoding (RLE),
and entropy coding over large collections of quantized
positions~\cite{vldb2026liu}. Although quantization operates
independently on each particle, aggregation and coding require
coordination across particles.

\begin{figure}
    \centering
    \includegraphics[width=\columnwidth]{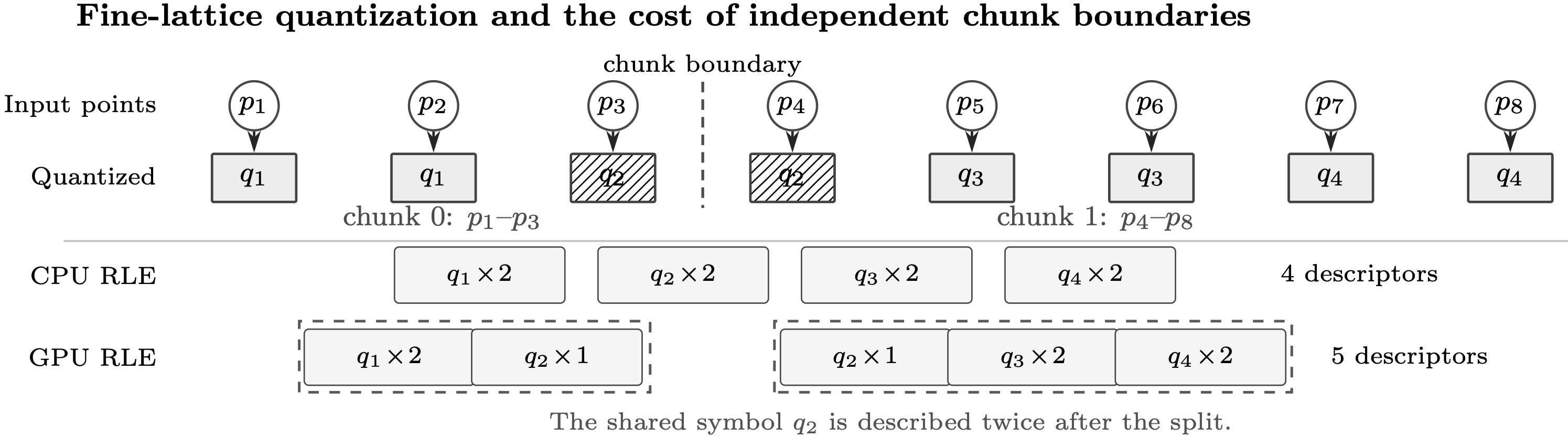}
    \caption{Chunk boundaries duplicate spatial descriptors.
    Eight input points map to four fine-lattice symbols;
    splitting between $p_3$ and $p_4$ causes $q_2$ to be described
    separately in both chunks, increasing the number of local
    RLE descriptors from four to five.}
    \label{fig:chunk-motivation}
    % \vspace{-1em}
\end{figure}

We partition the input into \emph{encoding chunks} of at most
1,024 consecutive points, each processed by a CUDA thread block
(CTA). This organization exposes GPU parallelism and confines
most encoding operations to a single CTA, but limits the
redundancy available to each encoder.
A quantized cell appearing in multiple chunks must be represented
separately in each one. Under a shared lattice reference frame,
let $Q_i$ denote the set of distinct quantized coordinates
in chunk $i$. The number of chunk--symbol pairs satisfies
\begin{equation}
    \sum_i |Q_i|
    \geq
    \left|\bigcup_i Q_i\right|.
    \label{eq:local-symbol-overhead}
\end{equation}
The difference counts repeated cell occurrences across chunks,
as illustrated in Fig.~\ref{fig:chunk-motivation}.
It does not determine the increase in encoded size,
which also depends on code lengths, metadata, and local origins.
Nevertheless, each chunk must amortize its headers and occupied-cell
descriptors over relatively few points, making compact local
representations important.

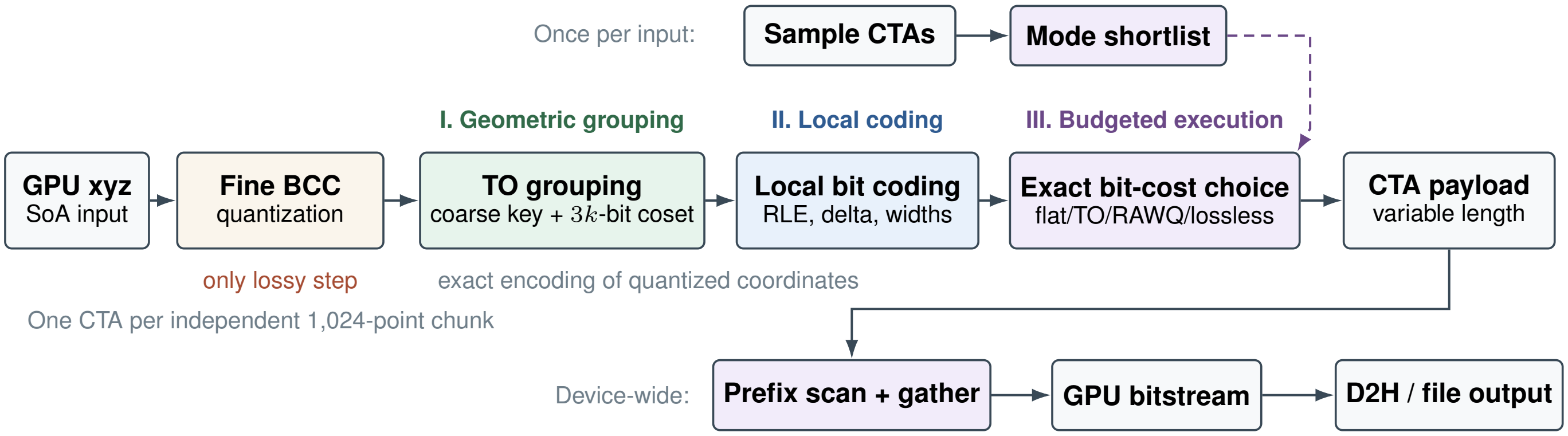
\begin{figure*}
    \centering
    \resizebox{\textwidth}{!}{% Editable, font-matched TikZ overview.  Units are centimeters.
% All boxes use the same base stroke weight; connectors share one style.
\begin{tikzpicture}[
  x=1cm,y=1cm,
  >=Latex,
  font=\sffamily\footnotesize,
  base/.style={draw=figStroke, line width=0.62pt, rounded corners=2pt,
    minimum height=1.00cm, align=center, inner xsep=3pt,inner ysep=3pt},
  plain/.style={base,fill=figNeutral},
  quant/.style={base,fill=figQuant},
  geom/.style={base,fill=figGeom},
  codec/.style={base,fill=figCodec},
  budget/.style={base,fill=figBudget},
  flow/.style={-{Latex[length=2.0mm,width=1.35mm]},draw=figStroke,line width=0.68pt},
  control/.style={-{Latex[length=1.8mm,width=1.3mm]},draw=figAccent,line width=0.68pt,densely dashed},
  annotation/.style={font=\sffamily\scriptsize,text=figMuted},
]
  % Main independently encoded chunk: same height, consistent gaps.
  \node[plain,minimum width=1.50cm] (xyz) at (0.79,0) {\textbf{GPU xyz}\\[-1pt]{\scriptsize SoA input}};
  \node[quant,minimum width=2.15cm] (bcc) at (2.91,0) {\textbf{Fine BCC}\\[-1pt]{\scriptsize quantization}};
  \node[geom,minimum width=2.57cm] (group) at (5.85,0) {\textbf{TO grouping}\\[-1pt]{\scriptsize coarse key + $3k$-bit coset}};
  \node[codec,minimum width=2.52cm] (code) at (8.93,0) {\textbf{Local bit coding}\\[-1pt]{\scriptsize RLE, delta, widths}};
  \node[budget,minimum width=2.56cm] (choose) at (12.03,0) {\textbf{Exact bit-cost choice}\\[-1pt]{\scriptsize flat/TO/RAWQ/lossless}};
  \node[plain,minimum width=2.20cm] (payload) at (15.10,0) {\textbf{CTA payload}\\[-1pt]{\scriptsize variable length}};
  \foreach \left/\right in {xyz/bcc,bcc/group,group/code,code/choose,choose/payload} {
    \draw[flow] (\left.east) -- (\right.west);
  }

  % Three clearly identified principles, aligned to their stages.
  \node[font=\sffamily\scriptsize\bfseries,text=figGeomDark,anchor=south]
    at ([yshift=2pt]group.north) {I. Geometric grouping};
  \node[font=\sffamily\scriptsize\bfseries,text=figCodecDark,anchor=south]
    at ([yshift=2pt]code.north) {II. Local coding};
  \node[font=\sffamily\scriptsize\bfseries,text=figBudgetDark,anchor=south]
    at ([yshift=2pt]choose.north) {III. Budgeted execution};

  % Sample pass is not replicated per chunk, and only suggests candidates.
  \node[annotation,anchor=east] at (7.36,1.72) {Once per input:};
  \node[plain,minimum width=2.20cm,minimum height=0.62cm]
    (sample) at (8.85,1.72) {\textbf{Sample CTAs}};
  \node[budget,minimum width=2.25cm,minimum height=0.62cm]
    (short) at (11.65,1.72) {\textbf{Mode shortlist}};
  \draw[flow] (sample.east) -- (short.west);
  \draw[control] (short.east) -- (13.65,1.72) -- (13.65,0.75) -- ([xshift=-1pt]choose.north east);

  % Quantization changes error; later stages encode the quantized data exactly.
  \node[annotation,text=figWarn,anchor=north] at (2.91,-0.61) {only lossy step};
  \node[annotation,anchor=north] at (6.75,-0.61) {exact encoding of quantized coordinates};

  % Device-wide assembly after all independent CTA payloads are produced.
  \node[annotation,anchor=east] at (7.30,-2.03) {Device-wide:};
  \node[budget,minimum width=2.75cm,minimum height=0.73cm]
    (scan) at (8.87,-2.03) {\textbf{Prefix scan + gather}};
  \node[plain,minimum width=2.18cm,minimum height=0.73cm]
    (stream) at (12.05,-2.03) {\textbf{GPU bitstream}};
  \node[plain,minimum width=2.18cm,minimum height=0.73cm]
    (output) at (15.10,-2.03) {\textbf{D2H / file output}};
  \draw[flow] (scan.east) -- (stream.west);
  \draw[flow] (stream.east) -- (output.west);
  \draw[flow] (payload.south) -- ++(0,-0.62) -| (scan.north);

  % Meaning of the execution boundary is stated without a large dashed box.
  \node[annotation,anchor=west] at (0.15,-1.27) {One CTA per independent 1,024-point chunk};
\end{tikzpicture}}
    \caption{\projectName{} workflow. BCC quantization is the
    only lossy step; hierarchical grouping and integer coding
    preserve quantized coordinates exactly. A device-side sampling
    pass forms a candidate shortlist, followed by exact per-chunk
    selection among shortlisted and fallback modes. Device-wide
    scan/gather assembles the variable-length CTA payloads into
    a contiguous stream for transfer or storage.}
    \label{fig:overview}
    % \vspace{-1em}
\end{figure*}

Figure~\ref{fig:overview} summarizes the design.
Hierarchical grouping shares coarse spatial keys among nearby
fine-lattice positions while retaining exact residuals.
Local coding compresses the keys and multiplicities into independent
streams. Cost-aware selection determines which representation
to use, while a bounded candidate search controls the GPU work
required to make that choice.

\subsection{Hierarchical TO Representation}

Hierarchical grouping represents neighboring fine BCC positions
through shared coarse spatial keys.
Each occupied fine-lattice position ordinarily contributes a key
to local RLE. A coarse truncated-octahedral (TO) cell can contain
several such positions, allowing them to share a key while
a fixed-width index identifies each point's fine position.
The representation trades savings in keys and counts against
the residual bits required per point.

Let $\Lambda$ be the fine BCC lattice.
At level $k\geq 1$, the coarse lattice is
\begin{equation}
    \Lambda_k=2^k\Lambda,
    \qquad m=2^k.
\end{equation}
For each fine coordinate $\mathbf q\in\Lambda$, we find its
nearest coarse center $\mathbf c_k(\mathbf q)\in\Lambda_k$
and encode the normalized coordinate
$\mathbf s=\mathbf c_k(\mathbf q)/m\in\Lambda$.
The coarse cells are the Voronoi regions of $\Lambda_k$
and retain the TO geometry.

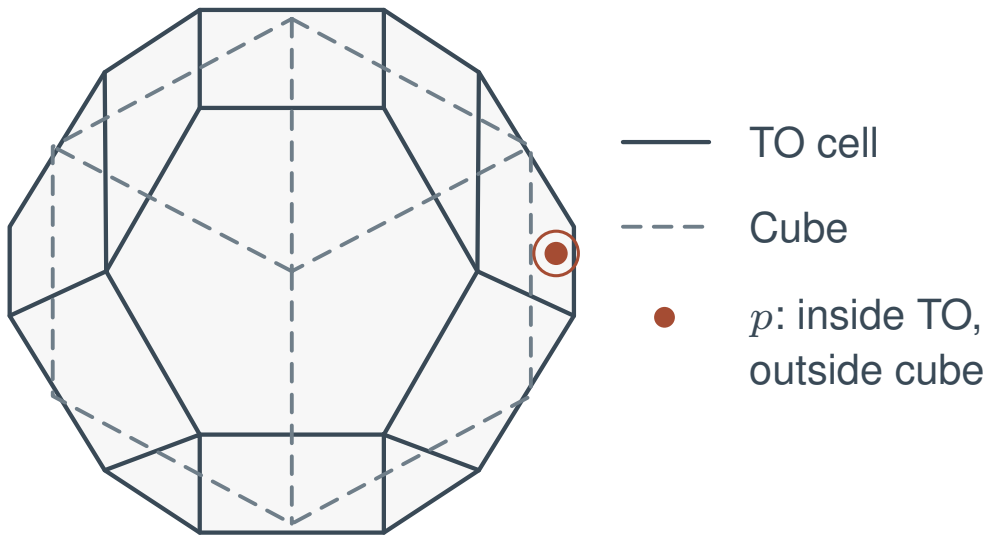
\begin{figure}
    \centering
    \resizebox{0.76\columnwidth}{!}
        {% Clean geometric comparison redrawn with TikZ: no (a)/(b) or old panel text.
\begin{tikzpicture}[x=0.88cm,y=0.88cm,line cap=round,line join=round]
  \def\linedark{figStroke}
  % Solid TO outline and visible edge network (projection).
  \draw[draw=figStroke,line width=0.72pt,fill=black!3]
    (-0.62,1.76) -- (0.62,1.76) -- (1.26,1.34) -- (1.90,0.30)
    -- (1.90,-0.30) -- (1.26,-1.34) -- (0.62,-1.76)
    -- (-0.62,-1.76) -- (-1.26,-1.34) -- (-1.90,-0.30)
    -- (-1.90,0.30) -- (-1.26,1.34) -- cycle;
  \draw[draw=figStroke,line width=0.72pt]
    (-1.25,0) -- (-0.62,1.10) -- (0.62,1.10) -- (1.25,0)
    -- (0.62,-1.10) -- (-0.62,-1.10) -- cycle;
  \draw[draw=figStroke,line width=0.72pt]
    (-0.62,1.76)--(-0.62,1.10)
    (0.62,1.76)--(0.62,1.10)
    (-1.26,1.34)--(-1.25,0)
    (-1.90,-0.30)--(-1.25,0)
    (1.26,1.34)--(1.25,0)
    (1.90,-0.30)--(1.25,0)
    (-1.26,-1.34)--(-0.62,-1.10)
    (-0.62,-1.76)--(-0.62,-1.10)
    (1.26,-1.34)--(0.62,-1.10)
    (0.62,-1.76)--(0.62,-1.10);
  % Dashed cubic cell, smaller at the same covering radius.
  \draw[draw=figMuted,line width=0.65pt,dash pattern=on 3pt off 2.2pt]
    (0,1.70)--(1.61,0.84)--(1.61,-0.84)--(0,-1.70)
    --(-1.61,-0.84)--(-1.61,0.84)--cycle
    (0,1.70)--(0,0)--(1.61,0.84)
    (0,0)--(-1.61,0.84)
    (0,0)--(0,-1.70);
  % A witness location: inside TO but outside the cubic cell.
  \fill[figWarn] (1.78,0.12) circle[radius=0.078];
  \draw[figWarn,line width=0.52pt] (1.78,0.12) circle[radius=0.15];
  % Compact legend, aligned outside the shape rather than overlapping.
  \draw[figStroke,line width=0.72pt] (2.23,0.87)--(2.81,0.87);
  \node[anchor=west,font=\sffamily\scriptsize,text=figStroke] at (2.94,0.87) {TO cell};
  \draw[figMuted,line width=0.65pt,dash pattern=on 3pt off 2.2pt]
    (2.23,0.30)--(2.81,0.30);
  \node[anchor=west,font=\sffamily\scriptsize,text=figStroke] at (2.94,0.30) {Cube};
  \fill[figWarn] (2.51,-0.31) circle[radius=0.07];
  \node[anchor=west,font=\sffamily\scriptsize,text=figStroke] at (2.94,-0.31) {$p$: inside TO,};
  \node[anchor=west,font=\sffamily\scriptsize,text=figStroke] at (2.94,-0.66) {outside cube};
\end{tikzpicture}}
    \caption{TO and cubic cells at equal covering radius.
    The red dot lies inside the TO cell and outside
    the cube. The larger TO cell volume can reduce the number
    of occupied coarse keys, with the encoded-size
    benefit depending on keys, counts, and residual costs.}
    \label{fig:hier-to}
    % \vspace{-10pt}
\end{figure}

At a fixed covering radius, a TO cell has greater volume
than a cube, which can reduce the number of occupied coarse
keys. Fig.~\ref{fig:hier-to} illustrates their different coverage.
The matched-radius cube ablation evaluates the effect on complete
encoded size, including keys, counts, and residuals.

Since $\Lambda_k$ is a sublattice of $\Lambda$ with index $m^3$,
the quotient contains exactly
\begin{equation}
    |\Lambda/\Lambda_k|=m^3=2^{3k}
    \label{eq:coset-cardinality}
\end{equation}
cosets. A fixed-width $3k$-bit index therefore identifies a coset
without unused index values.
Express a fine BCC coordinate in the lattice basis as
\begin{equation}
    \mathbf q
    =a(2,0,0)+b(0,2,0)+c(1,1,1),
    \qquad a,b,c\in\mathbb Z.
\end{equation}
Set $a_k=a\bmod m$, $b_k=b\bmod m$, and $c_k=c\bmod m$,
with residues in $\{0,\ldots,m-1\}$.
The coset index is
\begin{equation}
    \rho_k(\mathbf q)=a_k+m b_k+m^2c_k,
    \qquad 0\leq\rho_k<m^3.
    \label{eq:coset-index}
\end{equation}

The decoder recovers the fine coordinate from $\mathbf s$
and $\rho_k$.
It first decodes $a_k$, $b_k$, and $c_k$ and constructs
the coset representative
$\mathbf q_0=a_k(2,0,0)+b_k(0,2,0)+c_k(1,1,1)$.
It then computes
\begin{equation}
    \mathbf q
    =m\mathbf s+\mathbf q_0-\mathbf c_k(\mathbf q_0).
    \label{eq:coarse-reconstruction}
\end{equation}

Exact reconstruction relies on a translation-equivariant
coarse-center rule.
Within each cubic sublattice of $\Lambda_k$, per-axis rounding
places residuals in the half-open interval $[-m,m)$.
Ties between the two cubic sublattices are resolved toward
the lexicographically larger residual.
Consequently,
$\mathbf c_k(\mathbf q+\mathbf t)
=\mathbf c_k(\mathbf q)+\mathbf t$
for every $\mathbf t\in\Lambda_k$, including points on
cell boundaries.
Because $\mathbf q$ and $\mathbf q_0$ share a coset,
$\mathbf q-\mathbf q_0\in\Lambda_k$, giving
\[
    m\mathbf s
    =\mathbf c_k(\mathbf q)
    =\mathbf c_k(\mathbf q_0)+\mathbf q-\mathbf q_0.
\]
Rearranging yields Eq.~\eqref{eq:coarse-reconstruction}.
Integer arithmetic recovers the original fine-lattice coordinate
exactly, so hierarchical encoding adds no quantization error.

For a chunk containing $n_q$ valid quantized points,
the length in bits of a level-$k$ representation is
\begin{equation}
    L_k=H_k+D_k+C_k+3kn_q+E_k,
    \label{eq:hier-cost}
\end{equation}
where $H_k$ denotes metadata, $D_k$ and $C_k$ encode occupied-key
differences and multiplicities, and $E_k$ accounts for exceptions.
Compared with flat coding ($k=0$), hierarchy reduces size when
\begin{equation}
    (D_0+C_0)-(D_k+C_k)
    >
    3kn_q+(H_k-H_0)+(E_k-E_0).
    \label{eq:hier-break-even}
\end{equation}
The left side measures key and count savings; the right side
accounts for residual bits and changes in metadata and exception
costs. Exception terms cancel when their encoded costs are
identical across the compared modes.
This condition explains why the useful hierarchy level depends
on each chunk's occupancy and encoded-value distributions.

\subsection{Compact Spatial-Key Encoding}

Each chunk stores occupied spatial keys and their multiplicities.
We combine parity-aware key linearization, local RLE, delta coding,
and group-wise bit packing to reduce their encoded size.

Parity-aware linearization exploits the structure of BCC coordinates.
A valid coordinate $\mathbf q=(q_x,q_y,q_z)$ has components
of identical parity, making
$(q_x\!\gg\!1,q_y\!\gg\!1,q_z)$
an invertible integer representation.
The retained parity of $q_z$ determines the discarded parity
bits of $q_x$ and $q_y$.
We apply the same transformation to normalized coarse TO
coordinates. 
Then, the per-axis chunk minima
of the transformed coordinates are subtracted before linearization
within a local bounding box, producing
nonnegative integer keys for sorting and encoding.

Local RLE records distinct sorted keys
$K_0<K_1<\cdots<K_{u-1}$ and their occurrence counts $C_j$,
where $\sum_j C_j=n_q$.
We store the first key $K_0$, adjusted successive differences
\begin{equation}
    \delta_j=K_{j+1}-K_j-1,
    \qquad 0\leq j<u-1,
\end{equation}
and adjusted counts $C_j-1$.
These offsets map the smallest positive gap and run length
to zero for unsigned bit packing.

Group-wise widths adapt packing to local values in the delta
and count streams. For a group $g$, the required width is
\begin{equation}
    w_g=
    \left\lceil
    \log_2\bigl(1+\max_{x\in g}x\bigr)
    \right\rceil.
\end{equation}
We evaluate group sizes of 32, 64, 128, and 1,024 integer symbols,
counting both packed values and width metadata.
These sizes refer to delta or count symbols, rather than input
particles. Smaller groups localize the cost of unusually large
gaps or counts, while larger groups require less width metadata.
Selection uses their total encoded lengths.

Flat coding stores fine BCC keys; hierarchical coding stores
coarse keys, counts, and fixed-width coset indices.
For each mode, the encoded-length calculation includes every
field required by the decoder, including per-chunk headers.

\subsection{Budgeted Representation Selection}
\label{subsec:cost-selection}

The preferred representation depends on local spatial structure.
Repeated fine-lattice keys favor flat RLE.
Distinct nearby positions may benefit from shared coarse keys,
whereas dispersed positions can make hierarchical residuals
more expensive than the key savings they enable.

The candidate family $\mathcal M$ contains flat coding,
TO levels $k=1,\ldots,6$, direct packing of quantized coordinates
(\textsc{RawQ}), and uncompressed floating-point storage
(\textsc{Lossless}).
Exhaustive selection for chunk $B$ is
\begin{equation}
    m^*(B)
    =\operatorname*{arg\,min}_{m\in\mathcal M}L(B,m),
    \label{eq:mode-choice}
\end{equation}
where $L(B,m)$ includes the complete header, key, count,
residual, and exception fields.
The direct-coordinate and floating-point alternatives provide
fallbacks for chunks with limited spatial redundancy.

Exhaustive selection establishes the minimum encoded size
within this candidate family, but evaluating each lattice mode
can require another local sort and RLE pass.
Normal compression therefore uses a sampling-guided shortlist
$\widehat{\mathcal M}$ of lattice modes and evaluates
$\widehat{\mathcal M}\cup
\{\textsc{RawQ},\textsc{Lossless}\}$ for each chunk.
Selection remains exact within the evaluated set; sampling
controls which lattice modes enter that set.
Section~\ref{subsec:sample-selection} describes the shortlist
construction.

\section{Implementation}

\subsection{Block-Parallel Compression}

The compressor assigns each encoding chunk to a CUDA thread block.
Input coordinates reside in GPU memory in structure-of-arrays form.
Each CTA has 128 threads, processes eight points per thread,
and handles up to 1,024 input points.
Threads cooperatively quantize positions, construct spatial keys
and optional coset indices, and produce the selected representation.

Each CTA checks every finite point against the Euclidean bound
using the exact single-precision coordinate that the decoder
will reconstruct. The error check uses upward-directed rounding
to avoid accepting a violation because of floating-point rounding.
Points that overflow the integer key range, lose BCC parity
at large magnitudes, or fail the reconstruction check are stored
as raw 96-bit exceptions ($E_k$ in Eq.~\eqref{eq:hier-cost}).
Non-finite coordinates are also preserved verbatim.
The Euclidean guarantee applies to finite points; non-finite
values are retained without modification.

Within each CTA, a block-level radix sort groups equal spatial
keys. Hierarchical modes sort key--coset pairs together.
Warp-level comparisons identify run boundaries, and a block-wide
prefix scan produces unique-key positions and occurrence counts.
Sorting and communication remain local to the CTA.

Warp reductions compute maxima over 32-symbol groups.
The CTA combines these results to evaluate larger groups
and their width metadata. The resulting field lengths
guide representation selection and payload generation.

\subsection{Sampling-Guided Candidate Selection}
\label{subsec:sample-selection}

A device-side sampling pass applies exhaustive selection to
chunks $0,s,2s,\ldots$. For $n_B$ chunks, the stride is
$s=\max(\min(64,\lfloor n_B/64\rfloor),\lceil n_B/2048\rceil)$,
which limits the sample to at most 2,048 chunks.
The sampled outcomes determine a lattice-mode shortlist shared
by the main encoding pass.

Winning modes are counted with integer atomics.
A sample won by \textsc{RawQ} or \textsc{Lossless} adds no
lattice vote but still counts toward the total.
The default shortlist contains the most frequent lattice mode
and up to two additional modes that each win at least 10\%
of all samples; if no lattice mode wins, the shortlist contains
flat coding. Frequency ties are broken toward the lower
hierarchy level.
The fast configuration retains one lattice mode, while the
default retains up to three.

Each CTA starts from \textsc{Lossless}, then evaluates
\textsc{RawQ} and the shortlisted lattice modes from least to
most frequent, using complete encoded lengths.
A candidate replaces the current best only when strictly smaller,
so equal-size candidates retain the first evaluated mode.
Exhaustive selection follows the order \textsc{Lossless},
\textsc{RawQ}, flat, and levels $1$ to $6$.
With this fixed candidate order, selection is deterministic.
Inputs that fit in one resident wave of the compression kernel
(752 chunks on the RTX, 432 on the A100) use exhaustive
selection directly.

For larger inputs, the selected mode minimizes size within
the evaluated set and can differ from the full-family minimum
if sampling excludes a useful lattice level.
The shortlist thus limits repeated sorting while retaining
chunk-specific representation choices.

\subsection{Parallel Bitstream Generation and Reconstruction}

Each CTA generates its variable-length payload independently.
After selecting a representation, it computes field offsets
and writes the header, keys, counts, and optional residuals
into a shared-memory staging buffer.
Bitwise atomics coordinate updates to shared words where needed.
The payload and its length are written to a reserved
slot in device memory.

A device-side prefix scan computes exclusive offsets from
the chunk lengths. A gather kernel places the payloads
into a contiguous bitstream for transfer or storage.
Raw coordinates remain in device memory throughout encoding
and assembly; both operations are included in
GPU compression time.

The self-contained chunk format supports parallel decompression.
Each CTA reads a chunk header, reconstructs spatial keys through
prefix summation, and expands their run counts.
For hierarchical modes, Eq.~\eqref{eq:coarse-reconstruction}
recovers the fine BCC coordinate before floating-point
reconstruction.

The decoder preserves the quantized point multiset, including
multiplicities, but may change point order within a chunk.
Applications requiring correspondence with particle identities
or other attributes need additional association information.
The reported coordinate representation does not provide
order-preserving reconstruction.
\section{Evaluation}
\label{sec:eval}

We evaluate the compression efficiency of \projectName{} on
GPU-resident scientific point clouds and trace its effects from
encoded size to scientific output time. We first compare
rate--distortion behavior, visual fidelity, and GPU throughput
under a common, strictly checked Euclidean error bound.
Controlled experiments then isolate the savings from local integer
coding, hierarchical grouping, and exact residuals, followed by
the cost of selecting among representations. Finally, a
GPU-accelerated LAMMPS case study measures snapshot-output time,
simulation overhead, and reconstructed spatial statistics.

\subsection{Experimental Setup}
\label{sec:eval-setup}

\noindent\emph{Platforms.}
We use two platforms. One is a workstation with an AMD
Ryzen Threadripper PRO 9955WX CPU (16 cores), 512\,GB of memory,
and NVIDIA RTX PRO 6000 Blackwell Max-Q GPUs (96\,GB),
running Ubuntu 24.04 with CUDA 12.8, GCC 13.3, and NVIDIA
driver 580. The other is the Polaris system at
Argonne National Laboratory with an AMD EPYC 7543P CPU
(32 cores), 512\,GB of memory, and NVIDIA A100-SXM4 GPUs
(40\,GB), using CUDA 12.8 and NVIDIA driver 580.
Each experiment uses one GPU.

\medskip
\noindent\emph{Datasets.}
The benchmark covers six scientific point clouds with different
spatial structures: USGS2 and USGS (LiDAR), HACC (cosmology),
WarpX (plasma simulation), Vesicles (biological imaging),
and a Lennard--Jones (LJ) snapshot produced by LAMMPS
(molecular dynamics). Every input is evaluated in full
(Table~\ref{tab:eval-datasets}). HACC is the full-size EXASKY
snapshot containing the $x$, $y$, and $z$ arrays of one time step.
Section~\ref{sec:eval-lammps} describes the in-situ LAMMPS
workloads and their measurement procedure.

\begin{table}
\centering
\caption{Scientific point-cloud inputs used in the evaluation.
Every dataset is tested in full as raw float32 $xyz$ coordinates
(12\,B per point, no header). The size column gives the
uncompressed input size (1\,GB $=10^9$\,B), which is the
numerator of every compression ratio. All six datasets are
evaluated at seven error bounds (42 operating points).}
\label{tab:eval-datasets}
\setlength{\tabcolsep}{4pt}
\footnotesize
\begin{tabular}{llrr}
\toprule
Dataset & Domain & Points & Size \\
\midrule
USGS2    & LiDAR              & 734{,}077{,}453     & 8.81\,GB \\
HACC     & Cosmology          & 1{,}073{,}726{,}487 & 12.88\,GB \\
WarpX    & Plasma simulation  & 240{,}934{,}232     & 2.89\,GB \\
USGS     & LiDAR              & 15{,}291{,}339      & 183.5\,MB \\
Vesicles & Biological imaging & 1{,}748{,}952       & 21.0\,MB \\
LAMMPS   & Molecular dynamics & 67{,}108{,}864      & 805.3\,MB \\
\bottomrule
\end{tabular}
% \vspace{-1em}
\end{table}

\begin{figure*}
    \centering
    \includegraphics[width=\textwidth]{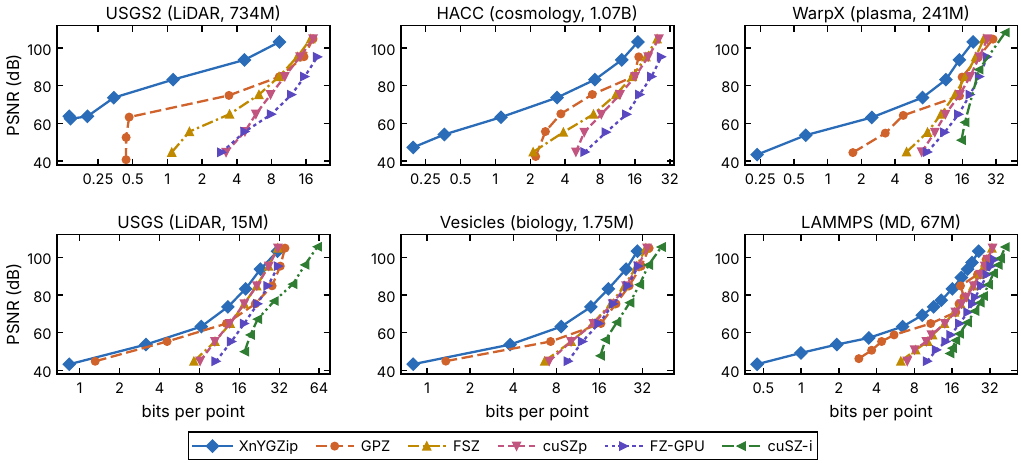}
    \caption{Rate--distortion comparison: PSNR versus bits per
    point (bpp $=96/\mathrm{CR}$); up and to the left is better.
    Each marker represents one error bound. A missing marker
    means the codec failed the strict Euclidean check or
    produced no output. The \projectName{} curve lies furthest
    to the left in every panel, with wider gaps toward low
    rates on USGS2, HACC, and WarpX.}
    \label{fig:eval-cr}
    % \vspace{-1em}
\end{figure*}

\medskip
\noindent\emph{Baselines.}
We evaluate five GPU compressors and two representation references.
GPZ is the particle-specific GPU baseline; the SZ-family codecs
cover alternative GPU coding strategies. The two references
help distinguish gains from spatial encoding and the costs of
global aggregation. We use the following versions:
\begin{itemize}
    \item GPZ (GitHub commit \texttt{27be4e6}):
    a GPU-native, error-bounded lossy compressor designed
    for particle data, using a four-stage parallel pipeline.
    It is the closest GPU baseline to \projectName{}.

    \item FSZ (v1.0.0, GitHub commit \texttt{e636364}):
    an SZ-family GPU compressor targeting high compression
    ratios and throughput for floating-point arrays.

    \item cuSZp (v3.0.0, GitHub commit \texttt{9a9645a}):
    an SZ-family compressor that fuses compression and
    decompression into a single CUDA kernel, combining
    delta and fixed-length encoding. We use its outlier mode,
    which gives its highest compression ratios.

    \item cuSZ-i (GitHub commit \texttt{91e1bc54}):
    a high-ratio GPU compressor based on multi-level spline
    interpolation followed by lossless encoding.
    It aborts on USGS2 and HACC (734M and 1.07B values
    per axis) because its internal buffer lengths are 32-bit,
    so it has no result on these datasets. HACC also exceeds
    its available device memory on the 40\,GB A100.

    \item FZ-GPU (GitHub commit \texttt{c7e83f7}):
    a cuSZ-derived compressor that fuses dual quantization,
    bit shuffling, and a lightweight lossless encoder into
    GPU kernels. It runs out of device memory on HACC
    on the 40\,GB A100.

    \item XnYZip (CPU) (GitHub commit \texttt{5de7ad4}):
    the published CPU implementation combining BCC
    quantization, global spatial reorganization, RLE,
    and entropy coding. We use a representative standalone
    operating point to examine the compression ratio
    available through global coding and its throughput cost.

    \item BCC + GPU-FOR (GitHub commit \texttt{4d90d77}):
    BCC quantization followed by the GPU-FOR, GPU-DFOR,
    and GPU-RFOR tile-based integer
    codecs~\cite{shanbhag2022gpuinteger}; we report the best
    of the three variants. This reference encodes on the CPU
    and uses the GPU decompressor. Its compressed
    size is compared separately from GPU-native throughput.
\end{itemize}

\medskip
\noindent\emph{Error bounds and metrics.}
We use seven relative error targets,
$R\in\{10^{-5},3\!\times\!10^{-5},10^{-4},
3\!\times\!10^{-4},10^{-3},3\!\times\!10^{-3},10^{-2}\}$,
with absolute Euclidean bound
$\epsilon=R\,\mathrm{diag}(P)$ for point cloud $P$.
Every valid configuration passes the pointwise check
$\|\mathbf p_i-\hat{\mathbf p}_i\|_2\leq\epsilon$.
Because spatial coding may reorder points within a chunk,
error validation does not rely on output array positions.
Each point is checked against the reconstruction
associated with its quantized lattice coordinate, and the
decoded quantized-coordinate multiset is verified for
equality.

Compression ratio (CR) is the uncompressed XYZ size divided
by the complete compressed bitstream size, including metadata.
We also report bits per point (bpp) and reconstruction quality,
$\mathrm{PSNR}=20\log_{10}(\mathrm{diag}(P)/\mathrm{RMSE})$,
where RMSE is computed from pointwise Euclidean errors.
These metrics pair a common maximum-error requirement
with the distortion actually incurred by each codec.

Per-axis compressors receive the coordinate bound
$\epsilon/\sqrt{3}$. Because floating-point rounding causes
several codecs to exceed the Euclidean bound, we tighten
the coordinate bound by a 1\% margin to
$0.99\,\epsilon/\sqrt{3}$, reducing their CR by at most 1.4\%.
Configurations that still fail validation or produce no output
have no rate--distortion result and are excluded from
standalone aggregate results.

\begin{figure*}
    \centering
    \includegraphics[width=\textwidth]{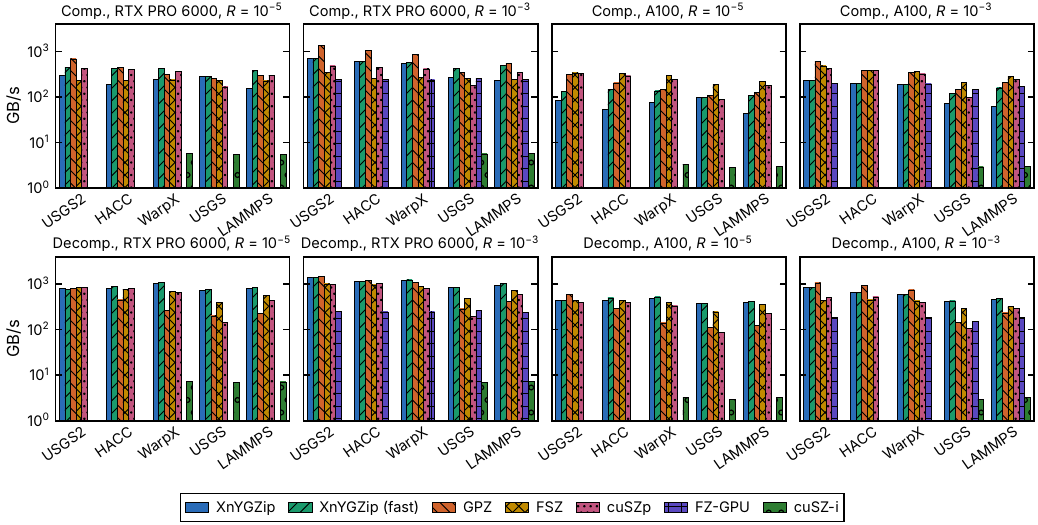}
    \caption{GPU compression (top) and decompression (bottom)
    throughput in GB/s of uncompressed input
    (log scale; higher is better) on the RTX PRO 6000
    (left two columns) and A100 (right two columns)
    at $R=10^{-5}$ and $10^{-3}$.
    Results include default and fast \projectName{}
    configurations. Vesicles is omitted because fixed
    per-call costs dominate its 21\,MB input.
    A missing bar means the codec violated the bound
    or produced no output. GPZ bars on HACC and LAMMPS
    at $R=10^{-5}$ are shown for completeness, although
    0.0008\% and 0.016\% of points, respectively, fail
    the strict check; these cells are excluded from
    throughput aggregates.}
    \label{fig:eval-throughput}
    % \vspace{-1em}
\end{figure*}

\medskip
\noindent\emph{Timing methodology.}
Compression and decompression throughput are measured as
uncompressed input bytes divided by GPU-resident API time.
CUDA-event measurements include mode sampling, chunk encoding,
device-wide prefix scan, and bitstream gather during compression,
and complete reconstruction during decompression.
Initial raw-data host-to-device transfers, compressed-data
device-to-host transfers, and file I/O are excluded from
codec timings and included where appropriate in the
LAMMPS output study.

We report medians of 30 runs after warm-up.
Every run uses exclusive GPU access, checked before measurement;
runs overlapping unrelated activity are repeated.
On the 40\,GB A100, the GPZ harness restores the HACC input
from host memory between repetitions, outside the timed interval,
because a second device copy does not fit.
Both platforms use the same error-bound validation and
timing procedure.

\subsection{Compression Efficiency and GPU Throughput}
\label{sec:eval-main}

\noindent\emph{Compression ratio.}
Across the benchmark grid, \projectName{} produces the smallest
stream among strictly valid GPU codecs at every dataset and bound.
Figure~\ref{fig:eval-cr} plots compressed rate against measured
reconstruction quality over the full sweep.
At a common bound, the geometric-mean CR advantage over
the strongest valid GPU baseline increases from $1.31\times$
at $R=10^{-5}$ to $4.01\times$ at $R=10^{-2}$.
The geometric mean over all 42 operating points is $2.12\times$,
reaching $10.83\times$ on HACC at $R=10^{-2}$.

Gains generally increase as looser bounds create more opportunities
for compact spatial coding. The two largest inputs, USGS2 and
HACC, achieve geometric-mean advantages of $3.71\times$
and $3.02\times$.
The smallest margin is $0.4\%$ over FSZ on USGS at $R=10^{-5}$,
showing that the size advantage depends on spatial structure
and error allowance.

\medskip
\noindent\emph{Rate--distortion behavior.}
Figure~\ref{fig:eval-cr} pairs each valid output's
PSNR with its bpp.
At loose bounds, \projectName{} can retain substantially higher
quality than its maximum-error allowance would suggest.
For example, USGS2 approaches a rate plateau as most chunks
use direct quantized-coordinate storage.

The equal-$R$ comparison establishes storage savings under
the same maximum-error requirement.
The PSNR--bpp curves additionally show the quality delivered
by those streams, without assuming that every codec uses
its full error allowance.

\begin{figure*}
    \centering
    \includegraphics[width=1.6\columnwidth]{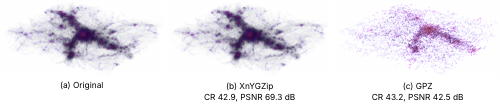}
    \caption{Particle density of a $40\times40\times8$
    HACC subregion
    ($[177,217]\times[179,219]\times[159,167]$,
    3.78M of the 1.07B particles) reconstructed at nearly
    equal compression ratios.
    Each panel uses ParaView Gaussian splatting into
    a density volume, displayed on a logarithmic scale
    with the same color map, opacity, and camera.
    (a) Original.
    (b) \projectName{} default at $R=5\times10^{-4}$
    ($\epsilon=0.22$), CR 42.9, and PSNR 69.3\,dB.
    (c) GPZ at $R=10^{-2}$ ($\epsilon=4.43$),
    CR 43.2, and PSNR 42.5\,dB.
    At nearly identical storage costs, \projectName{}
    achieves 26.8\,dB higher PSNR and retains the
    halos and connecting filaments.
    GPZ's coarse reconstruction loses much of this structure.}
    \label{fig:eval-viz}
    % \vspace{-1em}
\end{figure*}

\medskip
\noindent\emph{Visual fidelity at equal storage.}
PSNR summarizes coordinate errors, but scientific analysis
also depends on preservation of spatial structure.
We therefore compare reconstructions occupying nearly
the same storage.
On HACC, GPZ reaches CR 43.2 at $R=10^{-2}$;
\projectName{} reaches 42.9 at $R=5\times10^{-4}$,
a setting outside the seven-bound grid.
At this storage cost, \projectName{} uses a $20\times$
tighter bound and achieves PSNR 69.3\,dB,
compared with 42.5\,dB for GPZ.

Figure~\ref{fig:eval-viz} shows the corresponding
particle-density reconstructions.
\projectName{} retains the halos and their connecting filaments,
closely matching the original rendering.
GPZ's larger displacement allowance collapses particles
onto a coarse pattern: the densest regions remain visible,
but much of the halo and thin-filament structure is lost.
This example demonstrates how improved compression efficiency
can preserve more spatial detail at a fixed storage budget.

\medskip
\noindent\emph{Compression throughput.}
Compact spatial streams require additional local encoding work.
Figure~\ref{fig:eval-throughput} measures this cost at two
representative bounds on both platforms.
On the RTX PRO 6000, the default configuration reaches
$0.35$--$0.79\times$ GPZ's throughput on USGS2,
HACC, and WarpX.
At $R=10^{-3}$, the respective ratios are
$0.51\times$, $0.58\times$, and $0.64\times$.
On USGS, it reaches $0.77$--$1.28\times$ GPZ
and is faster at five of seven bounds.

Across the five datasets used for throughput aggregation,
the per-bound geometric mean is $0.53$--$0.72\times$ GPZ,
using only cells where GPZ passes the strict check.
The fast configuration reaches $0.71$--$0.98\times$ GPZ
and exceeds it in 11 of 33 valid cells.
On the A100, the corresponding ranges are
$0.37$--$0.59\times$ for default and
$0.57$--$0.75\times$ for fast.
The architectural difference is consistent with the costs
of repeated block-local sorting, run analysis, and bit packing.

Nsight Compute profiles on HACC provide further context.
On the RTX PRO 6000, main-kernel issue-slot utilization
is $49$--$50\%$ for \projectName{} and
$51$--$56\%$ for GPZ.
At $R=10^{-3}$ and $10^{-5}$,
DRAM bandwidth utilization is $37\%$ and $21\%$
for \projectName{}, compared with $62\%$ and $46\%$
for GPZ.
These measurements are consistent with substantial integer
and shared-memory execution costs, while encoding throughput
remains in the hundreds of GB/s on both GPUs.
Section~\ref{sec:eval-tradeoff} examines the effect of
the candidate-search budget.

\medskip
\noindent\emph{Decompression throughput.}
Figure~\ref{fig:eval-throughput} shows that independently
decodable chunks sustain high reconstruction throughput
across the tested bounds.
On the RTX PRO 6000, \projectName{} achieves
$1.18$--$2.43\times$ GPZ's geometric-mean throughput
per bound across five datasets.
Selecting the fastest valid competing decoder separately
for each cell gives a per-bound geometric-mean advantage
of $1.18$--$1.32\times$.

The per-dataset results show where this advantage varies.
At $R=10^{-3}$, throughput relative to GPZ is
$0.95\times$ on USGS2, $0.97\times$ on HACC,
$1.10\times$ on WarpX, and $3.02\times$ on USGS.
Across the three large inputs, it ranges from
$0.88$ to $1.47\times$ the fastest valid competing decoder.
On the A100, the per-bound geometric-mean ratios are
$1.02$--$2.10\times$ GPZ and
$0.98$--$1.14\times$ the fastest competing decoder.

HACC decompression on the RTX PRO 6000 uses
$74\%$ and $63\%$ of DRAM bandwidth at
$R=10^{-3}$ and $10^{-5}$, compared with
GPZ's $53\%$ and $38\%$.
This is consistent with a memory-limited decode path.
The results support a write-once/read-many use case:
spatial organization incurs an encoding cost once,
while reconstruction remains highly parallel.

\subsection{Understanding the Compression Gains}
\label{sec:eval-ablation}

We examine the contributions of local integer coding,
hierarchical grouping, and residual representation through
controlled comparisons that retain the same input,
fine quantizer, and error requirement.
Additional experiments measure the effects of chunk size
and input order.

\noindent\emph{Spatial coding beyond quantization.}
BCC quantization provides a common set of fine coordinates.
We encode these coordinates with the GPU-FOR family
and compare the result with \projectName{}.
Across the 42 operating points, \projectName{} achieves
$3.76\times$ the CR of BCC + GPU-FOR in geometric mean,
with individual ratios ranging from $1.11$ to $31.4\times$.
GPZ also exceeds BCC + GPU-FOR in 28 of its 40 valid
cells, by $1.74\times$ in geometric mean.
On HACC at $R=10^{-3}$, \projectName{} and GPZ achieve
$8.05\times$ and $2.45\times$ the CR of
BCC + GPU-FOR, respectively.
These comparisons demonstrate the benefit of organizing
quantized positions as spatial keys, multiplicities,
and optional exact residuals.

Chunk boundaries limit how many equal positions
can share a descriptor.
At $R=10^{-3}$, the 1,024-point chunks
contain $1.80\times$ as many distinct fine-key occurrences
on HACC and $1.93\times$ on WarpX as global aggregation.
Reducing chunk size to 256 points lowers CR from
85.9 to 58.3 on HACC and from 38.8 to 23.2 on WarpX,
while reducing HACC compression throughput by more than half.
Thus, execution granularity affects both encoded size
and compression throughput.

\begin{figure}
    \centering
    \includegraphics[width=\columnwidth]{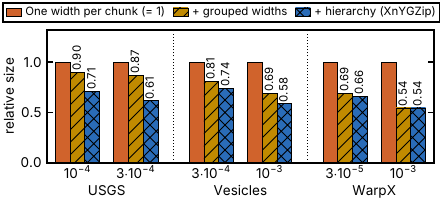}
    \caption{Compressed size after each design step,
    relative to flat BCC coding with one bit width per
    1,024-point chunk ($=1$), for three representative
    datasets at two bounds each (tick labels).
    Bars show, from left to right: one width per chunk;
    grouped bit widths; and grouped widths with per-chunk
    selection between flat coding and coarser TO levels
    using a $3k$-bit coset index
    (default \projectName{}).
    Both steps reduce size on USGS and Vesicles.
    On WarpX at $R=10^{-3}$, hierarchy is never selected,
    so the grouped-width result is unchanged.
    All steps share the quantization, chunks, and strict
    error bound. Aggregate results appear in the text.}
    \label{fig:eval-ablation}
    % \vspace{-1em}
\end{figure}

\medskip
\noindent\emph{Grouped integer widths.}
Figure~\ref{fig:eval-ablation} compares flat BCC coding
with one width per 1,024-point chunk against grouped widths.
Across the 42 cells, grouped widths reduce compressed size
by a median of $15.6\%$ and up to $45.6\%$.
The improvement comes from isolating large key gaps or
multiplicities within short groups, preventing their widths
from inflating the rest of the chunk.
The first two bars in each group illustrate this effect.
This more compact flat representation is the baseline
for measuring the additional benefit of hierarchy.

\medskip
\noindent\emph{Hierarchical grouping and exact residuals.}
Hierarchical TO grouping reduces the number of occupied
spatial keys but adds an exact $3k$-bit residual per
quantized point.
Relative to grouped-width flat BCC coding,
exhaustive hierarchy selection reduces compressed size
by up to $29.1\%$ on USGS, $15.3\%$ on Vesicles,
and $9.9\%$ on LAMMPS.
The largest additional reductions on USGS2, WarpX,
and HACC are $6.7\%$, $4.7\%$, and $2.5\%$,
respectively.
The third bar in Fig.~\ref{fig:eval-ablation}
shows the additional savings under default selection.

Residual width is important to these gains.
Replacing the coset index with the evaluated Morton
residual~\cite{morton1966} leaves at most $0.65\%$ improvement over flat
coding across all 42 cells, even with exhaustive search.
The bitstream breakdown below explains this difference
and why hierarchy is selected only for some chunks.

\medskip
\noindent\emph{TO versus cubic grouping.}
We compare each level-$k$ TO cell with a cube of the same
covering radius, using the same fine quantizer,
candidate search, key and count coding, and error check.
The cube has side length $2^k\sqrt{5/3}$ fine-lattice units.
At equal covering radius, the TO cell has $1.86\times$
the cube's volume.
At level one, the corresponding cubic residual requires
4 bits per point, compared with 3 for the TO coset.

Under exhaustive search across the 42 cells,
TO produces smaller streams in 25 cells,
with reductions of up to $10.1\%$ on Vesicles and
$8.6\%$ on USGS at $R=10^{-3}$.
The remaining 17 cells are equal within $0.05\%$,
with hierarchy selected for fewer than $0.5\%$ of chunks.
When a single level is forced, cubic encoding is larger
by $19.4\%$, $3.5\%$, and $2.7\%$ in geometric mean
at levels 1/2/3, respectively,
reaching $31.9\%$ in the largest case.
These results connect coarse-cell geometry and residual
representation to complete encoded size.

\begin{figure}
    \centering
    \includegraphics[width=\columnwidth]{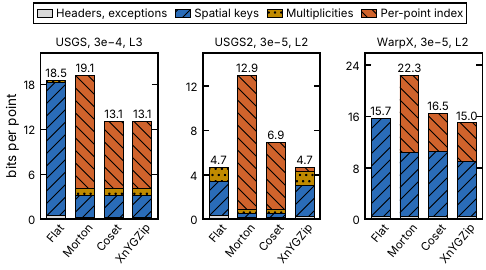}
    \caption{Compressed-stream composition in bits per point
    (lower is better) for three representative
    dataset--bound pairs. Numbers above bars give totals.
    Stacks contain headers and exceptions, spatial keys
    (delta-coded cell keys), multiplicities
    (points per cell), and per-point cell indices.
    \emph{Flat}: every chunk uses flat BCC coding.
    \emph{Morton} and \emph{Coset}: every chunk uses
    the level L$k$ shown in the panel title,
    with respectively $3k+6$ and $3k$ residual bits.
    \emph{\projectName{}}: default per-chunk selection.
    Forced hierarchy with Morton residuals is larger
    than flat coding in all three examples;
    coset residuals make it smaller on USGS.
    Default selection is no larger than either
    flat or forced-coset coding in these examples.}
    \label{fig:eval-stream}
\end{figure}

\medskip
\noindent\emph{Bitstream breakdown.}
Figure~\ref{fig:eval-stream} compares bitstream components
across three dataset--bound pairs.
On USGS at $R=3\times10^{-4}$, forced level-three
coset coding reduces the rate from 18.48 to 13.10 bpp,
whereas Morton residuals require 19.14 bpp.
The extra six bits per point in the Morton residual
offset the savings from hierarchical grouping.

Forcing hierarchy can also increase size.
On USGS2 at $R=3\times10^{-5}$, level-two
coset coding requires 6.9 bpp versus 4.7 bpp
for flat coding; default selection retains 4.7 bpp.
On WarpX at the same bound, default selection reaches
15.0 bpp, below flat coding (15.7 bpp)
and forced coset coding (16.5 bpp).
These results illustrate why per-chunk selection
is preferable to forcing a hierarchy level.

\begin{table}
\centering
\caption{Compression ratio under three orders of the same point set. \emph{Shuffled}: uniform random permutation; \emph{Morton}: offline sort by Morton code (21 bits per axis). \emph{Ours} is \projectName{}; \emph{Best} covers only the three tested baselines in this experiment, GPZ, FSZ, and cuSZp, and reports the strongest of them that passes the strict Euclidean check on the same reordered file.}
\label{tab:eval-order}
\setlength{\tabcolsep}{3pt}
\footnotesize
\begin{tabular}{llrrrrrr}
\toprule
 & & \multicolumn{2}{c}{Original} & \multicolumn{2}{c}{Shuffled} & \multicolumn{2}{c}{Morton} \\
\cmidrule(lr){3-4}\cmidrule(lr){5-6}\cmidrule(lr){7-8}
Dataset & $R$ & Ours & Best & Ours & Best & Ours & Best \\
\midrule
USGS  & $10^{-5}$ & 3.09  & 3.08  & 2.58 & 2.27 & 4.82  & 4.44  \\
      & $10^{-3}$ & 11.62 & 7.50  & 5.47 & 4.22 & 74.81 & 47.24 \\
WarpX & $10^{-5}$ & 4.81  & 3.87  & 2.48 & 1.86 & 4.66  & 3.36  \\
      & $10^{-3}$ & 38.76 & 20.28 & 5.10 & 4.10 & 40.29 & 23.20 \\
HACC  & $10^{-5}$ & 5.66  & 3.87  & 2.47 & 1.86 & 5.64  & 4.62  \\
      & $10^{-3}$ & 85.91 & 26.15 & 5.07 & 4.26 & 92.56 & 30.75 \\
\bottomrule
\end{tabular}
\end{table}

\medskip
\noindent\emph{Input order.}
Chunk-local coding relies on locality in the supplied order. Table~\ref{tab:eval-order} compresses each point set again after shuffling and after a Morton sort. Shuffling lowers every codec's ratio, yet \projectName{} still produces the smallest valid stream among the three tested baselines, by $1.14$--$1.33\times$. The Morton sort changes the ratio on HACC and WarpX by at most $8\%$, so their supplied order is already coherent, but raises it on USGS from 11.6 to 74.8 at $R=10^{-3}$. Our results thus apply to data in its supplied order.

\subsection{Compression--Throughput Trade-offs}
\label{sec:eval-tradeoff}

Evaluating more candidate representations can reduce encoded
size but requires additional local sorting.
We measure the benefit of limiting that search and compare
with CPU XnYZip to place independent GPU coding
in the context of global spatial aggregation.

\begin{table}
\centering
\caption{Compression throughput (GB/s) on the RTX PRO 6000
under three candidate-search budgets (higher is better).
Values are geometric means across seven error bounds,
using median GPU timings from 30 runs per configuration.
Budgets are measured in the same process.
Direct-storage fallbacks are available in every mode.}
\label{tab:eval-selection}
\setlength{\tabcolsep}{3pt}
\footnotesize
\begin{tabular}{lrrr}
\toprule
Dataset & Fast & Default & Exhaustive \\
 & \multicolumn{3}{c}{Compression throughput (GB/s)} \\
\midrule
USGS2 & 658 & 577 & 522 \\
HACC  & 532 & 399 & 316 \\
WarpX & 505 & 361 & 254 \\
USGS  & 385 & 342 & 174 \\
\bottomrule
\end{tabular}
\end{table}

\begin{figure*}
    \centering
    \includegraphics[width=\textwidth]{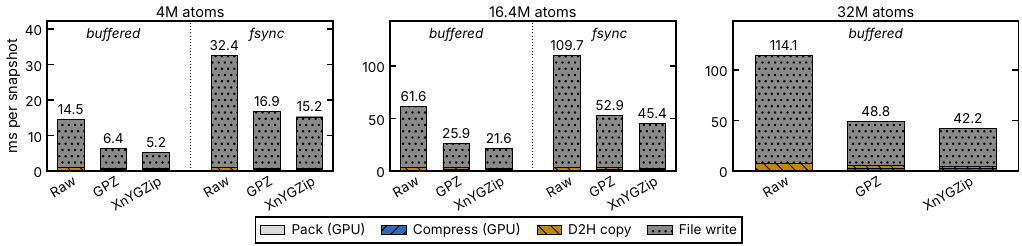}
    \caption{Time to write one coordinate snapshot from
    the running LAMMPS simulation (lower is better).
    Raw writes uncompressed float32 coordinates;
    GPZ and \projectName{} compress on the GPU
    at $\epsilon=10^{-3}\sigma$ and transfer and write
    only the compressed stream.
    \emph{Buffered}: buffered file writes,
    one snapshot every 10 steps.
    \emph{fsync}: every file is forced to storage,
    one snapshot every 50 steps.
    An offline check of a 32M-atom snapshot finds
    one GPZ point exceeding $\epsilon$ by $0.43\%$.}
    \label{fig:eval-insitu-time}
\end{figure*}

\noindent\emph{Search-space reduction.}
The representation family includes flat coding,
six TO levels, and direct-storage fallbacks.
Table~\ref{tab:eval-selection} compares three search
budgets using the same implementation.
Sampling identifies promising lattice modes once
per input, after which default selection compares
their exact chunk-local bit costs.

Across all datasets, default compressed size differs
from exhaustive search by at most $0.33\%$
at any tested bound.
Sampling budgets from 64 to 4,096 chunks keep this
difference within $0.43\%$ on USGS, HACC, and WarpX.
Default throughput is $1.11$--$1.96\times$
exhaustive throughput in the per-dataset aggregates.
Retaining one sampled lattice mode in the fast configuration
adds $1.12$--$1.40\times$ throughput over default,
with at most a $1.1\%$ reduction in geometric-mean CR
across bounds.
Thus, sampled candidate selection approaches exhaustive
compressed size at substantially lower encoding cost.

\medskip
\noindent\emph{Global CPU coding as a reference.}
The published CPU XnYZip provides a reference for the
compression available through global aggregation
and entropy coding.
On USGS2 at $R=10^{-4}$, it achieves CR 397.9,
compared with 85.8 for \projectName{}, producing
a $4.6\times$ smaller stream under the same strict bound.
The single-threaded in-memory CPU call achieves
0.19\,GB/s (median of three),
while \projectName{} reaches 592\,GB/s
on the RTX PRO 6000, a difference of about $3{,}100\times$.
Even idealized 32-thread scaling of the measured CPU
rate would remain about $100\times$ slower.

At this operating point, \projectName{} achieves
$0.62\times$ the throughput of GPZ, the fastest GPU codec,
and $8.3\times$ the CR of FSZ, the strongest GPU baseline
by compressed size.
The comparison illustrates both the compression available
to global coding and the throughput advantage of
independent GPU encoding in the evaluated implementations.

\subsection{In-Situ LAMMPS Case Study}
\label{sec:eval-lammps}

\noindent\emph{Integration and workload.}
LAMMPS~\cite{thompson2022lammps} is a molecular dynamics
simulator for large-scale particle systems.
We integrate \projectName{} into its GPU-enabled
KOKKOS/CUDA backend to measure snapshot-output costs.
A snapshot fix packs coordinates into a device-resident
structure-of-arrays buffer, invokes GPU compression,
and transfers the encoded stream to the host for writing.
The simulation advances using its original coordinates,
keeping force calculations independent of snapshot reconstruction.

\begin{figure}
    \centering
    \includegraphics[width=\columnwidth]{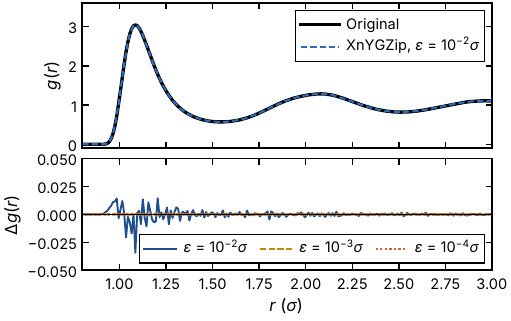}
    \caption{Effect of compression on the radial distribution
    function $g(r)$ of a 32M-atom LJ snapshot,
    computed with LAMMPS \texttt{compute rdf}
    using $0.01\sigma$ bins.
    Top: original and \projectName{} reconstruction
    at the loosest bound, $\epsilon=10^{-2}\sigma$;
    the curves overlap.
    Bottom: $\Delta g(r)=g_{\mathrm{rec}}(r)
    -g_{\mathrm{orig}}(r)$, with curves for
    $\epsilon=10^{-2}\sigma$, $10^{-3}\sigma$,
    and $10^{-4}\sigma$.
    Here $\sigma$ is the LJ length unit,
    approximately $0.9\times$ the nearest-neighbor distance.
    At $\epsilon=10^{-2}\sigma$, the largest
    $|\Delta g|$ is 0.034 near the first peak;
    at the two tighter bounds it remains below 0.001.}
    \label{fig:eval-insitu-rdf}
     % \vspace{-10pt}
\end{figure}

We use a single-component LJ liquid with 4M, 16.4M,
and 32M atoms on one RTX PRO 6000,
with output every $N=10$, 50, or 200 MD steps.
This study uses the fast configuration
(one sampled lattice mode per chunk)
for compressed sizes, timings, and reconstructions
in Figs.~\ref{fig:eval-insitu-time}
and~\ref{fig:eval-insitu-rdf}.
The same snapshot fix runs GPZ on identical packed coordinates.
No-output, raw-output, GPZ, and \projectName{} runs
are each measured three times in one session;
we report medians.
Here, error bounds are absolute LJ distances
$\epsilon$ in units of $\sigma$, distinct from
the relative $R$ used in the standalone evaluation.

\medskip
\noindent\emph{Snapshot-output time.}
Figure~\ref{fig:eval-insitu-time} measures the complete
per-snapshot path, separating GPU packing, compression,
device-to-host copy, and file writing.
With buffered output at $\epsilon=10^{-3}\sigma$
and $N=10$, \projectName{} reduces snapshot time
by $2.70$--$2.85\times$ relative to raw binary output
across the three system sizes.
GPZ takes $16$--$23\%$ longer under the same setup.
An offline check of the 32M-atom snapshot found one
GPZ-reconstructed point whose displacement exceeds
$\epsilon$ by $0.43\%$; we retain GPZ's output timings
as a performance reference.

At 32M atoms, the compression kernel accounts for only
$3.8\%$ of \projectName{} output time.
File writing remains dominant and scales with compressed size,
allowing the smaller stream to offset additional GPU encoding work.
The trend persists with \texttt{fsync}:
\projectName{} is $2.13$--$2.42\times$ faster
than raw output and $11$--$17\%$ faster than GPZ.

\medskip
\noindent\emph{Simulation slowdown and data movement.}
Reduced snapshot time also lowers simulation overhead.
With output every $N=10$ steps, raw output adds
$26.0\%$, $23.4\%$, and $21.0\%$
to no-output runtime for 4M, 16.4M, and 32M atoms,
respectively.
The corresponding overheads are
$12.3\%$, $10.3\%$, and $9.0\%$ for GPZ,
and $10.2\%$, $8.4\%$, and $7.4\%$
for \projectName{}.
Thus, \projectName{} reduces raw-output-induced overhead
by $61$--$65\%$ and GPZ's output overhead
by $17$--$19\%$.
Increasing $N$ lowers overhead for every configuration.

At $\epsilon=10^{-3}\sigma$, \projectName{} transfers
$2.85$--$2.89\times$ fewer bytes than raw output
and $1.20\times$ fewer than GPZ.
The transfer contains the completed compressed stream;
input coordinates remain on the GPU.
For reference, the measured single-threaded CPU XnYZip
output path takes roughly $590\times$ as long
per snapshot as \projectName{} on the 4M-atom system.

\medskip
\noindent\emph{Output-path sensitivity.}
Storage bandwidth changes the relative contributions
of encoding, transfer, and writing.
We examine this dependence with a sequential-stage
analytical model calibrated to the measured 32M-atom
LAMMPS run.
Raw output transfers and writes all $S$ input bytes.
A GPU codec compresses $S$ bytes, then transfers
and writes $S/\mathrm{CR}$ bytes.
CPU XnYZip transfers all $S$ bytes before compressing
them on the host.

All model parameters are measured for the 32M-atom snapshot
at $\epsilon=10^{-3}\sigma$: packing time,
device-to-host bandwidth (56.2\,GB/s),
and the compression times and CRs of GPZ
and \projectName{} inside the running simulation,
plus single-threaded CPU XnYZip timing
on the same snapshot.
We sweep the sink bandwidth from 0.01 to 1000\,GB/s.

\begin{figure}
    \centering
    \includegraphics[width=\columnwidth]{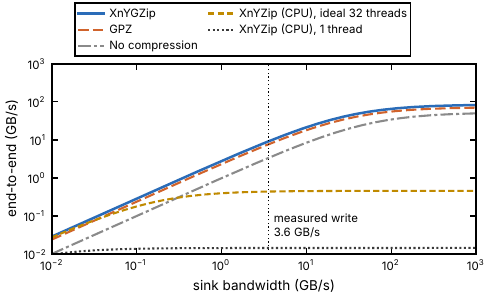}
    \caption{Modeled end-to-end output throughput for a
    GPU-resident 32M-atom LAMMPS snapshot
    (384\,MB, $\epsilon=10^{-3}\sigma$)
    versus storage bandwidth (log scales; higher is better).
    The sequential model includes GPU packing, compression
    (if applicable), D2H transfer, and file writing.
    GPU codecs transfer and write $S/\mathrm{CR}$ bytes,
    while raw output and CPU XnYZip transfer $S$ bytes.
    Parameters are measured in the LAMMPS study;
    the 32-thread CPU curve assumes ideal scaling.
    The dotted line marks measured write bandwidth.}
    \label{fig:eval-output-model}
    % \vspace{-10pt}
\end{figure}

Within this model, \projectName{} achieves the highest
end-to-end rate throughout the sweep
(Fig.~\ref{fig:eval-output-model}).
At the measured write bandwidth of 3.6\,GB/s,
modeled snapshot times for raw output, GPZ,
and \projectName{} are within $3\%$ of measurements.
Even with an unlimited sink, the model predicts that
compressing and copying the smaller stream is
$1.6\times$ faster than copying raw coordinates.
CPU XnYZip remains below 0.46\,GB/s
even with ideal 32-thread scaling.

The model projects how the measured result changes
with storage bandwidth and separates the effects
of encoding work and transferred volume.
The LAMMPS measurements provide its end-to-end
validation point.

\medskip
\noindent\emph{Scientific fidelity.}
We assess preservation of particle structure through
the radial distribution function $g(r)$ and coordination
number, computed with LAMMPS routines on original
and reconstructed snapshots.
Figure~\ref{fig:eval-insitu-rdf} shows closely overlapping
RDF curves at $\epsilon\leq10^{-3}\sigma$.
For 32M atoms, the mean absolute RDF difference
over $r\in[0,3\sigma]$ is approximately
$7.7\times10^{-5}$ at $\epsilon=10^{-3}\sigma$.
At $\epsilon=10^{-2}\sigma$, the first peak shifts
by one $0.01\sigma$ bin and its height decreases
by approximately $0.61\%$.
Mean coordination statistics remain close
to their original values.

These measurements characterize snapshot-level spatial
structure. Trajectory analyses additionally require
correspondence between persistent particle identities,
which the coordinate representation alone does not preserve.
\section{Conclusion and Future Work}
\label{sec:conclusion}

We presented \projectName{}, a GPU-native, error-bounded compressor
for scientific point clouds. The design addresses coupled challenges
in chunk-parallel spatial coding: fragmented redundancy, local
descriptor overhead, and the cost of selecting among representations.
Hierarchical truncated-octahedral grouping, exact coset residuals,
compact local coding, and budgeted representation selection produce
compact, independently decodable streams without additional
quantization error. Across six scientific datasets and seven error
bounds, \projectName{} achieves a 2.12$\times$ geometric-mean
compression-ratio improvement over the strongest valid GPU baseline
at each operating point, trading additional encoding work for
smaller streams while retaining competitive decompression throughput.
Integration with GPU-accelerated LAMMPS reduces snapshot-output
latency by up to 2.85$\times$ and output-induced simulation overhead
by up to 65\%.

The data management contribution is an adaptive block-encoding
strategy for spatial data under a geometric error constraint.
Each chunk selects among physical representations according
to its occupancy and complete encoded cost, while independent
decoding supports parallel reconstruction.
The results connect these representation choices to storage volume,
data movement, and output latency, demonstrating why compression
should be assessed across the complete data path.

Future work will investigate order-preserving spatial coding and
its trade-offs in compressed size and GPU throughput.
Retaining correspondence with particle identities would extend
support to trajectory analysis and other applications that track
particles across snapshots.
We also plan to extend \projectName{} to additional GPU architectures,
particularly AMD GPUs, and investigate how execution granularity
and memory organization affect representation selection and coding
performance.

%%% ack for AI usage

\section{Acknowledgements}
The authors used ChatGPT (OpenAI) and Claude (Anthropic) for language editing and grammar improvement. All technical content was developed and verified by the authors.

% \ifCLASSOPTIONpeerreview
% \else
% \section*{Acknowledgments}

% \fi

\newpage

\bibliographystyle{IEEEbib}
\bibliography{refs}

\end{document}